\documentclass[11pt,a4paper]{article}
\usepackage[T1]{fontenc}
\usepackage{lmodern,amsmath,amssymb,mathtools,booktabs,microtype}
\usepackage[margin=21mm]{geometry}
\usepackage[hidelinks]{hyperref}
\numberwithin{equation}{section}
\allowdisplaybreaks[1]
\newcommand{\dd}{\mathrm d}
\newcommand{\ee}{\mathrm e}
\newcommand{\ms}{m_s}
\newcommand{\Lop}{\mathcal L}
\title{How a Small Dilaton Mass Shifts Black Hole Extremality}
\author{Karim Benakli\\[3pt]
\small Laboratoire de Physique Th\'eorique et Hautes \'Energies (LPTHE),\\
\small Sorbonne Universit\'e, CNRS, 4 Place Jussieu, 75005 Paris, France\\
\small \texttt{\href{mailto:kbenakli@lpthe.jussieu.fr}{kbenakli@lpthe.jussieu.fr}}}
\date{}
\begin{document}
\maketitle
\vspace{-0.8em}
\begin{abstract}
A massless dilaton allows charged black holes to carry more charge per unit mass than Reissner--Nordstr\"om black holes. Giving the dilaton a mass suppresses this excess for black holes larger than its Compton wavelength, while smaller black holes remain close to their massless dilatonic counterparts. We investigate how the extremality bound begins to depart from its massless value. We consider the Garfinkle--Horowitz--Strominger coupling and a quadratic potential for a dilaton of mass $m_s$, and denote by $Q$ the magnitude of the geometric charge, normalized so that the Reissner--Nordstr\"om extremal mass is $Q/\sqrt{2}$. For static, spherically symmetric, asymptotically flat black holes with a single charge and a regular simple outer horizon, we find that the infimum of the geometric ADM mass at fixed $Q$ is $Q/2+Q^2m_s/8+o(Q^2m_s)$ in reduced Planck units as $m_sQ\to0^+$. The leading correction is therefore linear in $m_s$, rather than quadratic as previously anticipated. Its origin lies far from the black hole, at distances of order $1/m_s$, where the scalar field is screened. We derive a lower bound valid on all branches in this class and construct a family of regular solutions that approaches it at leading order as the horizon area and the dilaton mass tend to zero. Our numerical results are in good agreement with the analytical prediction. We discuss the implications for the Weak Gravity Conjecture with stabilized moduli and for black hole fragmentation.
\end{abstract}

\section{Introduction}
Four-dimensional Einstein--Maxwell--dilaton theory admits charged black holes that differ markedly from their Reissner--Nordstr\"om (RN) counterparts~\cite{GM,GHS}. An electric or magnetic charge sources the dilaton, generating a radial profile along which the effective gauge coupling varies. With Newton's constant $G_N$, the reduced Planck mass is $M_{\rm Pl}=(8\pi G_N)^{-1/2}$; we use units in which $\hbar=c=M_{\rm Pl}=1$. We denote the canonical dilaton by $\phi$ and set its asymptotic value to zero. For the GHS solution of Ref.~\cite{GHS}, the gauge kinetic function normalized to its asymptotic value is $B(\phi)=\ee^{-k\phi}$ with $k=\sqrt2$.

In the absence of a potential, the dilaton also mediates a long-range attractive force. Let $M_{\rm BH}$ be the physical ADM mass of the black hole. We use the geometric ADM mass $M=G_NM_{\rm BH}$, which has dimensions of length, and denote by $q$ the geometric charge in the normalization of Ref.~\cite{HH}. For the GHS coupling, singly charged black holes obey $q^2\le 2M^2$, rather than the RN bound $q^2\le M^2$. In more realistic settings, however, a potential stabilizes the dilaton and fixes its value at infinity. Let $\ms$ denote the mass of the dilaton about this minimum. Even the simplest choice, a quadratic potential $V(\phi)=\ms^2\phi^2/2$, changes the long-distance physics by giving the scalar force a finite range.

The effect of this potential depends on the size of the black hole relative to the Compton wavelength $1/\ms$ of the dilaton, as measured by the dimensionless product $\ms M$~\cite{HH,GH}. For large black holes ($\ms M\gg1$), the potential keeps the dilaton close to its minimum and the geometry approaches the RN solution. In the opposite regime ($\ms M\ll1$), the scalar can still develop a substantial profile near the black hole, and the massless dilatonic solution provides the natural starting point.

While the physics of these two limiting regimes is well understood, less is known about how the extremality bound begins to depart from its massless value. Since the dilaton mass enters the field equations through $\ms^2$, one might naturally expect the leading correction to be quadratic. This is indeed what was anticipated in Eq.~(3.7) of Ref.~\cite{HH} for a singly charged black hole in the limit of vanishing Einstein-frame horizon area, with the coefficient left undetermined. However, the mass measured at infinity depends not only on the geometry near the horizon but also on the scalar profile far away from it. At distances of order $1/\ms$, screening becomes important no matter how small the dilaton mass is, and the expansion in $\ms^2$ ceases to be uniform in radius. We show that this infrared effect gives rise to a correction linear in $\ms M$ and determine its coefficient. Understanding how this interpolation begins is particularly relevant to the Weak Gravity Conjecture in theories with stabilized moduli~\cite{WGC}. It also complements the study of scalar field excursions induced by charged black holes in the presence of a potential~\cite{excursions}.

To calculate this correction, we start from the Einstein-frame action, with $g=\det g_{\mu\nu}$ the metric determinant, $\mathcal R$ the Ricci scalar and $F_{\mu\nu}$ the Abelian field strength, whose normalization absorbs the asymptotic gauge coupling:
\begin{equation}
 S=\int \dd^4x\sqrt{-g}\left[\frac{\mathcal R}{2}-\frac12(\nabla\phi)^2-\frac12\ms^2\phi^2-\frac14\ee^{-k\phi}F_{\mu\nu}F^{\mu\nu}\right],\qquad k=\sqrt2.
\label{eq:action}
\end{equation}
We take a magnetic charge with magnitude $Q=\sqrt2|q|>0$. In the usual spherical angles $\theta,\varphi$, this corresponds to $F_{\theta\varphi}=Q\sin\theta$. The electric case follows by electric--magnetic duality together with $\phi\to-\phi$, since the potential is even. We denote the areal radius of the outer horizon by $H$, so that its area is $4\pi H^2$. Our analysis concerns static, spherically symmetric, asymptotically flat solutions with a single charge, finite ADM mass, and a regular simple outer horizon ($H>0$), with a regular scalar and lapse. We write $M_{\min}(Q,\ms)$ for the infimum of the masses of these solutions at fixed charge, and $Q_{\max}(M,\ms)$ for the supremum of their charges at fixed mass.

For sufficiently small positive $m_sQ$, regular solutions exist at fixed $Q>0$, and we find
\begin{equation}
 M_{\min}(Q,\ms)=\frac Q2+\frac{Q^2\ms}{8}+o(Q^2\ms),\qquad \ms Q\to0^+.
\label{eq:main}
\end{equation}
Writing the charge supremum in the RN normalization as $q_{\max}=Q_{\max}/\sqrt2$, we obtain
\begin{equation}
 \frac{q_{\max}^2}{M^2}=2-2\ms M+o(\ms M),
\label{eq:qbound}
\end{equation}
as $m_s M\to0^+$. The bound is approached by solutions whose positive horizon area tends to zero in the small-mass limit.

\section{Radial equations and the infrared mass shift}
Let $r$ be the areal radius, $t$ the time coordinate normalized at infinity, and $\dd\Omega^2$ the metric on the unit two-sphere. In terms of the mass function $m(r)$ and redshift function $\delta(r)$, the metric reads
\begin{equation}
 \dd s^2=-\ee^{2\delta}F\dd t^2+F^{-1}\dd r^2+r^2\dd\Omega^2,
 \qquad F=1-2m/r,\qquad V=\tfrac12\ms^2\phi^2,\qquad B=\ee^{-k\phi}.
\end{equation}
A prime denotes a derivative with respect to $r$, while a subscript $,\phi$ denotes a derivative with respect to the scalar. We denote the radial scalar flux by $J(r)$ and horizon values by a subscript $H$, for instance $\phi_H=\phi(H)$. The radial equations, together with the boundary conditions, read
\begin{align}
 m'&=\frac{r^2F\phi'^2}{4}+\frac{r^2 V}{2}+\frac{Q^2B}{4r^2},\label{eq:mprime}\\
 \delta'&=\tfrac12r\phi'^2,\qquad
 J'=\ee^\delta\left(r^2V_{,\phi}-\frac{kQ^2B}{2r^2}\right),\qquad J=\ee^\delta r^2F\phi',\label{eq:scalar}\\
 m(H)&=H/2,\qquad F'(H)>0,\qquad F(r)>0\ (r>H),\qquad (\phi,\delta,m)\to(0,0,M)\ (r\to\infty).
\end{align}
Regularity at $H$ determines the scalar derivative through
\begin{equation}
 H^2F'(H)\phi'(H)=H^2 V_{,\phi}(\phi_H)-\frac{kQ^2 B(\phi_H)}{2H^2}.
\end{equation}
We use a subscript $0$ for the massless GHS reference solution~\cite{GM,GHS} at the same $Q,H$. Its geometric ADM mass is $M_0$, and $r_+$ and $r_-$ locate the horizon and the zero-area singular surface, respectively, in the original GHS radial coordinate. The scalar charge $D_\phi$ is defined by the asymptotic profile $\phi_0(r)=D_\phi/r+O(r^{-3})$. In terms of the areal radius,
\begin{equation}
 r_+=\sqrt{Q^2+H^2},\quad r_-={Q^2}/{r_+},\quad M_0=r_+/2,
 \quad \phi_0=k\operatorname{arsinh}\frac{r_-}{2r},\quad D_\phi=\frac{Q^2}{k\sqrt{Q^2+H^2}}.
\label{eq:ghs}
\end{equation}
With the shorthand $\Sigma(r)=\sqrt{r_-^2+4r^2}$, the remaining reference functions are $\ee^{\delta_0}=2r/\Sigma$ and $F_0=(\Sigma^2/4r^2)[1-2r_+/(r_-+\Sigma)]$.

Keeping $Q$ and the areal coordinate fixed, we denote a variation along a family of static solutions by a dot, and the explicit variation of its potential at fixed $\phi$ by $\dot V_{\rm exp}$. Varying the mass equation, using the scalar equation to combine terms, gives
\begin{equation}
 \left[\ee^\delta\left(\dot m-\tfrac12r^2 F\phi'\dot\phi\right)\right]'
 =\tfrac12\ee^\delta r^2\dot V_{\rm exp}.
\label{eq:massvariation}
\end{equation}
For a finite outer wall at $r=L>H$, set $\delta(L)=0$ and denote the prescribed scalar value there by $\phi_L=\phi(L)$. Let $\kappa_L$ be the surface gravity with this time normalization. At fixed $Q$ the corresponding variation is
\begin{equation}
 \dd m(L)=\frac{\kappa_L}{2}\dd H^2+\frac12\int_H^L\ee^\delta r^2\dd V_{\rm exp}\,\dd r+\frac12J(L)\dd\phi_L,
 \qquad \kappa_L=\frac12\ee^{\delta(H)}F'(H).
\label{eq:wallvariation}
\end{equation}
At fixed $H,Q$ and vacuum, the boundary terms at spatial infinity and at the horizon vanish, and hence on a differentiable family, or in the integrated form obtained from finite-wall continuation,
\begin{equation}
 \left.\frac{\partial M}{\partial\ms}\right|_{H,Q}=\frac{\ms}{2}\int_H^\infty\ee^\delta r^2\phi^2\,\dd r.
\label{eq:dM}
\end{equation}
The mass derivative with respect to $\ms^2$ at zero mass on a finite wall with the scalar datum held at its GHS value grows as $D_\phi^2 L/4+O(1)$. Thus the Taylor expansion in $\ms^2$ cannot be extended to spatial infinity term by term.

On the Compton scale $X=\ms r$, the metric approaches the flat metric as $\ms\to0^+$ at fixed $X>0$. Writing $\Phi(X)=\phi(X/\ms)/\ms$ for the rescaled scalar, with a subscript $X$ denoting differentiation, we obtain the limiting equation and its decaying solution
\begin{equation}
 (X^2\Phi_X)_X=X^2\Phi,\qquad \Phi\longrightarrow D_\phi\frac{\ee^{-X}}{X}.
\label{eq:yukawa}
\end{equation}
We fix the normalization by matching the scalar flux to the massless solution on $r_+\ll r\ll\ms^{-1}$. This describes the leading field at fixed $X>0$, not the true asymptotic behavior as $r\to\infty$ at fixed mass: the magnetic field then gives $\phi\sim Q^2/(k\ms^2 r^4)$.

For a regular family at fixed positive $H,Q$ converging on compact exterior intervals and in horizon data to GHS, assume bounded mass and Eq.~\eqref{eq:dM} in differential or integrated form. Choose a fixed radius $R_0>4\sup M$ sufficiently far from the black hole and let $R\ge R_0$ be a comparison radius. In what follows $C$ denotes a positive estimate constant that may change from line to line. We use the estimates of Sec.~\ref{sec:exterior}, with constants that may depend on the fixed black hole and mass bound but not on $\ms$ or $r$. In particular $0\le\phi\le C/r$ and $|J|\le C$ in the far region. Integration of the scalar equation gives $|J(r)-J(R)|\le C\ms^2r^2+C/R$ for $r\ge R\ge R_0$. First taking the small-mass limit at $r=X/\ms$, then $R\to\infty$ and $X\downarrow0$, fixes the limiting flux to $-D_\phi$ and hence the coefficient in Eq.~\eqref{eq:yukawa}. For cutoffs $0<\varepsilon<1<T$ in the rescaled integral, the interval $0<X<\varepsilon$ outside $R_0$ contributes at most $C\varepsilon$; the far tail $X>T$ contributes at most $C/T$ by the scalar energy estimate \eqref{eq:tail} established there. The fixed inner region contributes $O(\ms)$ by compact convergence. We can therefore take the limit under the integral. Writing $M(H,Q,\ms)$ for the mass along the fixed-area family, we obtain
\begin{align}
 \frac{\partial M}{\partial\ms}&=\frac{D_\phi^2}{2}\int_0^\infty\ee^{-2X}\dd X+o(1)=\frac{D_\phi^2}{4}+o(1),\\
 M(H,Q,\ms)&=\frac{\sqrt{Q^2+H^2}}2+\frac{Q^4\ms}{8(Q^2+H^2)}+o(\ms).
\label{eq:fixedarea}
\end{align}
For the quadratic potential, Sec.~\ref{sec:construct} supplies the required family for $0<H/Q<H_0$ and sufficiently small $\ms Q$, with a positive dimensionless constant $H_0$ independent of $\ms$; at other fixed areas the statement remains conditional.

The positive sign reflects a loss of scalar binding energy. Far from the black hole, where spacetime is nearly flat, we can describe it as a point particle with action $S_{\rm pp}=-\int\mathcal M(\chi)\,\dd\tau$, where $\tau$ is its proper time, $\chi=M_{\rm Pl}\phi$ is the dimensionful canonical scalar and $\mathcal M(\chi)$ is the mass function matched at fixed charge and horizon area. Matching to the massless GHS solution gives the scalar monopole $s=-\mathcal M'(0)=4\pi M_{\rm Pl}D_\phi$, with the derivative taken with respect to $\chi$. At leading order the field obeys $(-\nabla^2+\ms^2)\chi=s\,\delta^{(3)}(\mathbf r)$, and the field energy together with its coupling to the source reduces to $-\tfrac12 s\chi(0)$. The point-source field diverges at the origin, but the difference between the massive and massless solutions is finite,
\[
 \Delta\chi(0)=\lim_{r\to0}\frac{s}{4\pi r}\left(\ee^{-\ms r}-1\right)=-\frac{s\ms}{4\pi}.
\]
At a fixed matching radius, the explicit mass term changes the short-distance matching only at higher order in $\ms$, whereas the regular part of the scalar shifts at linear order. The energy therefore increases by $-\tfrac12 s\Delta\chi(0)=s^2\ms/(8\pi)$. Multiplication by $G_N$ gives the geometric ADM mass shift $D_\phi^2\ms/4$ found above.

The canonical scalar normalization and the linear worldline coupling in Eqs.~(1) and (2) of Ref.~\cite{BHP} identify their mediator mass $\mu$ with $\ms$ and their coupling $c_{i,1}$ with $s$. Their Eq.~(35) then gives the field-energy contribution $-s^2\ms/(8\pi)$. At fixed black hole charge and horizon area, the response of the matched source mass to the displaced scalar adds $+s^2\ms/(4\pi)$. The sum determines the positive ADM mass shift.

This fixed-area calculation alone does not establish Eq.~\eqref{eq:main}: its remainder need not be uniform as $H\downarrow0$, and other families could have smaller masses. Section~\ref{sec:lower} excludes a smaller leading coefficient on other branches, and Sec.~\ref{sec:construct} provides the uniform estimates needed to reach the bound.

\section{A lower bound independent of the branch}\label{sec:lower}
For $k=\sqrt2$, the mass constraint can be rearranged into a useful identity in which the contributions to the mass excess are manifestly positive. Set
\begin{equation}
 f=\sqrt F,\qquad b=\frac{Q\ee^{-\phi/k}}{2r},\qquad \gamma=\frac{rf\phi'}{k},\qquad c=f+b.
\end{equation}
Then the mass equation and the definition of $b$ imply
\begin{equation}
 f^2+2rf f'=1-\gamma^2-2b^2-r^2V,\qquad rf b'=-fb-\gamma b,
 \qquad 2rf c'=1-c^2-(\gamma+b)^2-r^2V.
\end{equation}
Introduce the positive integrating factor
\begin{equation}
 I(r)=r\exp\left[-\int_r^\infty\left(\frac{1+c(s)}{2sf(s)}-\frac1s\right)\dd s\right].
\end{equation}
Since $r(1-c)\to M-Q/2$, integration of the equation for $1-c$ gives the exact identity
\begin{equation}
 M-\frac Q2=I(H)(1-b_H)+\int_H^\infty\frac{I}{2rf}\left[(\gamma+b)^2+r^2 V\right]\dd r .
\label{eq:defect}
\end{equation}
For a simple outer horizon the singular coefficient $1/f$ is integrable. Moreover $HF'(H)=1-2b_H^2-H^2V_H>0$, so $b_H<1/\sqrt2$. All contributions in Eq.~\eqref{eq:defect} are nonnegative for our potential. This recovers the value of the massless dilatonic charge bound. Reference~\cite{GKLTT} gives the massless dilatonic Bogomol'nyi bound for arbitrary dilaton coupling (Sec.~6, Eq.~(6.16)); for unit dilaton coupling it gives $M\ge q/\sqrt2=Q/2$ in our charge normalization. Equation~\eqref{eq:defect} is a direct spherical identity for the present system with nonnegative $V$; its positive integral also retains the energy cost of the distant screened scalar.

For the following estimates and the construction of Sec.~\ref{sec:construct} we use charge units ($Q=1$): all lengths and geometric masses are divided by $Q$, and the scalar mass parameter becomes $\nu=\ms Q$. It suffices to consider $M\le1$, since larger masses already satisfy the small-$\nu$ bound. Monotonicity of $m$ gives $H\le2$, $0<F\le1$, and $F\ge 1-2/r$ in the exterior. Choose a fixed radius $R_0>4$ in these units. For $r\ge R_0$, the gradient part of the mass constraint gives $\int_{R_0}^\infty r^2\phi'^2\dd r\le C$ and hence $|\phi(r)|\le C/\sqrt r$. Throughout this section the positive estimate constants $C$ can be chosen independently of $H$, $\nu$ and the solution under the stated upper mass bound. Since $(1+c)/(2rf)-1/r=(1+b-f)/(2rf)\ge0$, one has $r\ee^{-C/r}\le I\le r$. For a comparison radius $R\ge R_0$, in particular, $I/(2rf)\ge\ee^{-C/R}/2$ for $r\ge R$ and this weight is also bounded above. Set
\begin{equation}
 \gamma_0=r\phi'/k+1/(2r),\qquad \Delta_\gamma=\gamma+b-\gamma_0.
\end{equation}
The two terms in $\Delta_\gamma$ are bounded by $C|\phi'|$ and $C|\phi|/r$, respectively. Thus $\int_R^\infty \Delta_\gamma^2\dd r\le C/R^2$. Introduce the exterior comparison energy $\mathcal E_R$ given below. Young's inequality applied to the square in Eq.~\eqref{eq:defect} gives, for $0<\epsilon<1$,
\begin{equation}
 M-\frac12\ge (1-\epsilon)\ee^{-C/R}\mathcal E_R-\frac{C}{\epsilon R^2},
 \qquad \mathcal E_R=\frac12\int_R^\infty\left[\gamma_0^2+\frac{\nu^2 r^2\phi^2}{2}\right]\dd r.
\label{eq:comparison}
\end{equation}
Write $Y=r\phi$. An integration by parts gives
\begin{equation}
 \mathcal E_R=\frac14\left[\int_R^\infty(Y'^2+\nu^2Y^2)\dd r+\frac{(Y(R)-1/k)^2}{R}\right].
\end{equation}
The boundary term at infinity vanishes: finite mass implies that $Y$ and $Y'$ are square integrable on $(R,\infty)$ at each $\nu>0$. Completing the square $Y'+\nu Y$, then minimizing the resulting quadratic function of $Y(R)$, yields
\begin{equation}
 \int_R^\infty(Y'^2+\nu^2Y^2)\dd r\ge\nu Y(R)^2,
 \qquad \mathcal E_R\ge\frac{\nu}{8(1+\nu R)}.
\end{equation}
Choose $R=\nu^{-3/4}$, $\epsilon=\nu^{1/4}$. The errors in Eq.~\eqref{eq:comparison} are at most $O(\nu^{5/4})$. Restoring units, there are constants $C,\nu_0>0$, independent of the branch and of $H$, such that for $0<\ms Q<\nu_0$
\begin{equation}
 M\ge\frac Q2+\frac{Q^2\ms}{8}-CQ(\ms Q)^{5/4}.
\label{eq:lower}
\end{equation}
The lower bound relies only on the constraint, a regular simple outer horizon, the prescribed vacuum and finite mass. It requires neither an expansion near a singular horizon nor uniqueness of the solution.

\section{Approaching the mass bound}\label{sec:construct}
Letting $H$ tend to zero in Eq.~\eqref{eq:fixedarea} requires uniform estimates. We obtain them by following a family of solutions from the massless theory. We choose positive constants $H_0$, $\nu_0$ and $L_0$ (decreasing $\nu_0$ if necessary) and construct this regular family for $0<H<H_0$ and $0\le\nu<\nu_0$, first with a finite wall $L>L_0$ and $\phi(L)=\delta(L)=0$. The constants exist but are not computed; $\nu_0$ does not depend on $H$ or $L$. 

\subsection{The exterior and the massless limit}\label{sec:exterior}
For the quadratic potential, any regular solution with zero wall value is nonnegative and nonincreasing. A negative minimum violates the scalar equation, including at the regular horizon. Write $v=r\phi'$ for the scalar derivative with respect to $\log r$. If $v$ becomes positive on an interval, the force $r^4\ee^{k\phi}V_{,\phi}-k/2$ is strictly increasing there for $\nu>0$, and the scalar equation prevents $v$ from crossing back to a negative value. This contradicts the zero outer datum. The $\nu=0$ case follows directly from the negative flux source. The same arguments apply at infinity.

Under the upper bound on the wall mass $m(L)\le1$, the outer region has $F$ bounded below by a strictly positive constant. The gradient energy bounds the scalar flux at some point in a fixed exterior annulus. With $J\le0$, $J'\ge-k/(2r^2)$ and $-C/r\le\delta\le0$, one obtains for $r\ge R_0$, with a sufficiently large fixed $R_0$,
\begin{equation}
 0\le\phi\le C/r,\quad |\phi'|\le C/r^2,\quad |J|\le C,\quad F=1+O(r^{-1}),\quad \delta=O(r^{-2}).
\label{eq:outer}
\end{equation}
The same estimates hold for asymptotically flat solutions. Multiplying the scalar equation by $\phi$ and integrating between a radius $R\ge R_0$ and the wall $L$ gives
\begin{equation}
 \int_R^L\ee^\delta r^2(F\phi'^2+\nu^2\phi^2)\dd r
 =-\phi(R)J(R)+k\int_R^L\ee^\delta\frac{B\phi}{2r^2}\dd r\le C/R .
\label{eq:tail}
\end{equation}
It follows that $m(L)-m(R)\le C/R$ and that $\nu\int_{R_0}^L\ee^\delta r^2\phi^2\dd r\le C$ (split at $1/\nu$ when this radius lies inside the wall). Constants are independent of $L,H,\nu$ in the specified mass cap.

On the finite interval we use the integrating factor $I_L$, with $I_L'/I_L=(1+c)/(2rf)$ and $I_L(L)=L$. The finite-wall version of Eq.~\eqref{eq:defect} gives $L[1-f(L)-b(L)]>0$ and $m(L)\ge1/2-1/(8L)$ for the zero wall datum. Consider a sequence of such regular solutions, indexed by $i$, with $\nu_i\to0$, $L_i\to\infty$ and $\limsup m_i(L_i)\le1/2$. The positive identity tends to zero at the wall. Its local integrated form gives $0<I_L(r)(1-f-b)\le I_L(L)(1-f(L)-b(L))$. On any fixed annulus sufficiently far out the integrating factor is comparable to $r$, and the nonnegative defect integral tends to zero; hence $1-f-b\to0$ and $\gamma+b\to0$ in the limiting equations. The bounds \eqref{eq:outer} and the radial equations give compactness including first derivatives. Introducing $u=\ee^{-\phi/k}$ for the limiting scalar, we find that each limit satisfies
\begin{equation}
 f=1-\frac{u}{2r},\qquad u' =\frac{u^2}{r(2r-u)},\qquad u=\ee^{-\phi/k},\qquad u(\infty)=1.
\end{equation}
These relations integrate to $1/r=1/u-u$: the unique limit is extremal GHS. We denote its fields by a subscript $e$:
\begin{equation}
 \phi_e=k\operatorname{arsinh}(1/(2r)),\qquad F_e=\frac{1+4r^2}{(1+\sqrt{1+4r^2})^2},\qquad \ee^{\delta_e}=\frac{2r}{\sqrt{1+4r^2}}.
\label{eq:seedlim}
\end{equation}
Since $F_e>0$ at every positive radius, continuous dependence on the initial data, integrating inwards, extends this convergence to every compact subset of $r>0$ and forces $H_i\to0$. Otherwise a horizon would be reached in an interval where the limit is strictly positive. In particular, a sufficiently small upper mass excess, sufficiently small $\nu$ and sufficiently large $L$ force all existing solutions into a prescribed neighborhood of \eqref{eq:seedlim} on any fixed annulus, with $H$ small. The thresholds can be chosen simultaneously by contradiction with a sequence tending to the above limit. So far we have used only properties of existing solutions, without assuming that they can be continued in the scalar mass.

\subsection{The region near the horizon}
It is convenient near the horizon to use $x=\log(r/H)$ as the radial coordinate. Subscripts $x$ denote derivatives with respect to it. In addition to $v=\phi_x=r\phi'$, we define $P=r^2V$, $E=B/(2r^2)$ and $A=1-P-E$. The equations in these variables are
\begin{equation}
 F_x=A-F(1+v^2/2),\quad Fv_x=r^2V_{,\phi}-kE-Av,\quad \delta_x=v^2/2.
\label{eq:xsys}
\end{equation}
Put $Z=k\phi+2\log r$, $w=Z_x=2+kv$, $h=\delta-\log(2r)$ and $\Xi=r^2(V_{,\phi}/k-V)$. Then
\begin{equation}
 E=\tfrac12\ee^{-Z},\qquad Fw_x+Aw=2(1-\ee^{-Z}+\Xi),\qquad (h+Z)_x=w^2/4.
\label{eq:Zsys}
\end{equation}
Choose $\epsilon_0=1/20$, a small fixed $r_0$ and a large fixed $R_0$. The compactness result ensures $H<r_0$ and $|Z(r_0)|<\epsilon_0/2$ inside a sufficiently small mass range above $1/2$, as well as closeness to extremal GHS on $[r_0,R_0]$. As we follow the solutions, require $|Z|\le\epsilon_0$ for $H\le r\le r_0$. In this set $P+|\Xi|\le C\nu^2 r^2(1+\log^2r)\le\epsilon_0/4$ if $\nu_0$ is sufficiently small. A first contact at $Z=\epsilon_0$ would have $w=0$, $w_x\le0$ at an interior maximum, contradicting \eqref{eq:Zsys}. The regular horizon equation gives the same contradiction at a one-sided maximum at $H$, where $w_H\le0$. At $Z=-\epsilon_0$ the right-hand side of the $w$ equation is strictly negative, excluding an interior or one-sided horizon minimum in the same manner. The value at $r_0$ remains in the strict interior. This keeps the solutions we follow inside the prescribed range; it does not constrain arbitrary branches.

Within this set $A>0.4$. Let $j=-v/k$ and $\mathcal D=HF'(H)$. Forward comparison for the $w$ equation with its regular horizon value then gives
\begin{equation}
 |w|<1/3,\quad 5/6\le j\le7/6,\quad \mathcal D>0.4,\quad F\ge\frac{0.4}{3}[1-(H/r)^3].
\label{eq:core}
\end{equation}
The final inequality follows from the first equation of \eqref{eq:xsys}. Equation~\eqref{eq:Zsys} bounds $\ee^\delta\le Cr$ inside the core, using the outer bound at $r_0$. In particular $\nu\int_H^{r_0}\ee^\delta r^2\phi^2\dd r=O(\nu)$, uniformly in $H$. The same order holds on the intermediate fixed annulus.

To continue the solution at a finite wall, we must check that its boundary value responds to changes in the horizon scalar. Vary the horizon scalar at fixed $H,Q,\nu$ and denote the resulting scalar response by $y(r)=\partial\phi(r)/\partial\phi_H$. Eliminating the metric variations with \eqref{eq:massvariation} and the variation of $\delta'$ yields the homogeneous scalar operator $\Lop$, with radial coefficients $p$ and $W$:
\begin{equation}
 \Lop y=(p y')'-\ee^\delta W y,\quad p=\ee^\delta r^2F,\qquad W=r^2 V_{,\phi\phi}+\frac{B}{r^2}+\ee^{-\delta}(\ee^\delta r^3 F\phi'^2)'.
\end{equation}
Using \eqref{eq:xsys}, this is equivalently
\begin{equation}
 W=\nu^2r^2[(j\phi-k)^2-1]+2[(1+j)^2E-j^2].
\label{eq:W}
\end{equation}
The charge bracket is strictly positive in the core by \eqref{eq:core} and $E\ge\ee^{-\epsilon_0}/2$. On the intermediate annulus it is positive by compact convergence: for the extremal GHS profile, with $j_e=-r\phi_e'/k$, the bracket equals $j_e^2$. In the outer region the flux bound and closeness at $R_0$ give $-J(r)\le -J(R_0)+k/(2R_0)=1/k+o(1)$, where the error is made small by choosing $R_0$ large and then the mass excess and scalar-mass thresholds small. Thus $j^2\le3E/4$ there, and $j\phi=O(r^{-2})$. The potential term in \eqref{eq:W} is bounded below by $-\nu^2r^2$ in the core and intermediate region, and by $\nu^2r^2/2$ sufficiently far out. Hence, for some positive constant $c_0$ on the prescribed mass and core ranges, $W\ge c_0(E+\nu^2r^2)>0$. The regular solution with $y(H)=1$ satisfies $p y'(H)=0$, so $(py')'=\ee^\delta Wy$ keeps it positive and increasing up to the wall. In particular, at fixed parameters, the wall value $\phi(L)$ has a strictly positive derivative $y(L)$ with respect to $\phi_H$.

\subsection{Continuation and removal of the wall}
Near a simple horizon with $\mathcal D>0$, the regular shot is a smooth function of its horizon value and parameters. To see this, define $G=r^2V_{,\phi}-kE$ and introduce the auxiliary radial function $g(x)$ through $F=xg(x)$. Writing $\phi=\phi_H+\int_0^xv(t)\dd t$ and integrating \eqref{eq:xsys}, we obtain
\begin{align}
 g(x)&=\int_0^1\{A(sx)-sxg(sx)[1+v(sx)^2/2]\}\dd s,\\
 v(x)&=\int_0^1\left\{\frac{G(sx)}{g(sx)}+\left[1-\frac{A(sx)}{g(sx)}\right]v(sx)\right\}\dd s.
\end{align}
The initial values are $g(0)=\mathcal D$ and $v(0)=G_H/\mathcal D$. The derivatives of the integrands in $(g,v)$ at $x=0$ vanish at these data, since the variations of $G/g$ and $-Av/g$ cancel. The dependence of $A,G$ through the integrated scalar brings an additional factor of interval length. Thus the equations are contractions on a small sup-norm ball for a sufficiently short interval, uniformly on compact sets of positive $H,\mathcal D$. The integral equations also give smooth dependence on the parameters, which extends away from the horizon by the ordinary differential equations.

At $\nu=0$ the exact wall seed is GHS with auxiliary exterior scalar $b_s=O(L^{-1})$ chosen so that $\phi(L)=0$. In this shifted solution replace $Q^2$ by $\ee^{-kb_s}$ in \eqref{eq:ghs} and add $b_s$ to the scalar. Its wall mass is $\sqrt{1+H^2}/2+O(L^{-1})$, and $Z_H=\log(1+H^2\ee^{kb_s})$. For small $H$ and large $L$ the seed is in the strict interior of the mass and core neighborhoods above: its $Z$ is increasing in $r$, with $Z_H\ge0$ and $Z(r_0)<\epsilon_0/2$. Since the wall value has a nonzero derivative with respect to the horizon scalar, we can follow the solution as $\nu$ increases. Equation~\eqref{eq:wallvariation}, the core estimate and \eqref{eq:tail} bound the increase in $m(L)$ by $C(\nu+\nu^2)$, uniformly in $H,L$ up to any first exit. Choose the initial seed margin and $\nu_0$ so that this increase cannot exhaust the mass margin. The first-contact argument prevents exit from the core neighborhood. None of these estimates assumes that the solution exists beyond the first possible exit.

If continuation terminates at an interior value of $\nu$, the horizon values and slopes at fixed positive $H,L$ are in a compact regular set by \eqref{eq:core}. The metric bounds, exterior estimates and continuous dependence on the horizon data provide a limiting regular solution on $[H,L]$. The limit still lies strictly inside the prescribed ranges and has $y(L)>0$, so its local implicit graph extends the continuation, a contradiction. This yields a common parameter range $0<H<H_0$, $0\le\nu<\nu_0$, $L>L_0$. For fixed $H,\nu$ these locally unique solutions on this branch depend smoothly on $L$: the implicit neighborhoods along a compact continuation lift connect to the common smooth seed. Differentiating the zero-wall condition gives $\partial_L\phi_H=-\phi'(L)/y(L)\ge0$. The bounded horizon value therefore has a limit as $L\to\infty$. Continuous dependence on the horizon data and the uniform metric estimates give a regular positive-area solution on every compact exterior interval. The exterior field and tail mass estimates give the prescribed flat vacuum and convergence of the mass to its ADM value.

At finite walls we integrate \eqref{eq:wallvariation} as the dimensionless scalar mass and the area vary. Let $\sigma$ denote an intermediate value of the scalar mass parameter $\nu$, and write $\phi_\sigma$ and $\delta_\sigma$ for the corresponding fields. Passing to the limit is legitimate: at each fixed $\sigma>0$, the contribution beyond $R$ to the amplitude derivative is bounded by $C/(\sigma R)$, while the total derivative has an integrable majorant $C(1+\sigma)$ independent of the wall. The area integral on any compact positive-area interval is bounded by $\kappa_L\le1/(2H)$. With $M(H,\nu)$ the geometric ADM mass in charge units along the constructed family and $\kappa(H,\nu)$ its surface gravity normalized at infinity, we obtain
\begin{align}
 M(H,\nu)&=\tfrac12\sqrt{1+H^2}+\frac12\int_0^\nu\sigma\int_H^\infty\ee^{\delta_\sigma}r^2\phi_\sigma^2\dd r\,\dd\sigma,\label{eq:integrated}\\
 M(H_2,\nu)-M(H_1,\nu)&=\tfrac12\int_{H_1^2}^{H_2^2}\kappa(\sqrt t,\nu)\dd t>0\quad (0<H_1<H_2<H_0).
\label{eq:area}
\end{align}
We have thus avoided assuming differentiability of the shooting map on the infinite interval at zero scalar mass.

\subsection{The small-mass limit}
The integrated law gives $M\to1/2$ as $H,\nu\to0$ along the constructed family. The compactness result applies also to the flat problem (the same proof uses the ADM identity) and gives convergence to \eqref{eq:seedlim} at every fixed positive radius. To determine the coefficient of the outer field, take an intermediate scalar mass $\sigma\in(0,\nu]$ and set $X=\sigma r$, $\Phi=\phi_\sigma(X/\sigma)/\sigma$. The bounds \eqref{eq:outer} give compactness in $C^1$ on positive compact $X$ intervals; the limiting scaled equation is \eqref{eq:yukawa}. The growing mode is excluded by $|\Phi|\le C/X$. Integration of the flux equation gives
\begin{equation}
 |J(r)-J(R)|\le C\sigma^2r^2+C/R,\qquad r\ge R\ge R_0.
\end{equation}
Taking the limit at $r=X/\sigma$, then $R\to\infty$ and $X\downarrow0$ fixes the coefficient to the limiting seed scalar charge $1/k$. For any sequence $H,\nu\to0$, $0<\sigma\le\nu$, the same argument gives the same limit. For cutoffs $0<\varepsilon<1<T$, the rescaled integral of $\sigma\ee^\delta r^2\phi^2$ is bounded by $C\varepsilon$ on $X<\varepsilon$ outside $R_0$ by \eqref{eq:outer}, and by $C/T$ on $X>T$ by \eqref{eq:tail}. The contribution from $r<R_0$ is $O(\sigma)$ by the core estimates. Hence the amplitude integrand in \eqref{eq:integrated} obeys
\begin{equation}
 \frac{\sigma}{2}\int_H^\infty\ee^{\delta_\sigma}r^2\phi_\sigma^2\dd r\longrightarrow\frac{1}{4k^2}=\frac18
\end{equation}
uniformly for the stated joint limit. Choosing the regular horizon $H=\nu$ makes its reference area contribution $O(\nu^2)$. This produces solutions with $M=1/2+\nu/8+o(\nu)$. Together with the lower bound \eqref{eq:lower}, this proves the leading infimum \eqref{eq:main} without excluding any disconnected branches.

At each fixed $0<H<H_0$ the same finite-wall bounds give subsequential compact convergence as $\nu\to0$, including horizon data, with a regular simple horizon. The limiting massless solution is the GHS solution at this $H,Q$ and vacuum: the equation for $Z$ at $\nu=0$ has right-hand side $2(1-\ee^{-Z})$ in \eqref{eq:Zsys}; a negative minimum is excluded since $Z\to+\infty$ at infinity. If $Z_H=0$, local horizon uniqueness would give the solution $Z=0$, $F=[1-(H/r)^2]/4$, which has the wrong asymptotic scalar. Thus $Z_H>0$, and the horizon data coincide with a shifted GHS solution with $\ee^{kb_s}=\ee^{k\phi_H}-H^{-2}>0$. Uniqueness of the regular shot identifies the exterior, and its vacuum value sets $b_s=0$. This verifies the fixed-area convergence hypothesis used in Sec.~2 on the constructed domain.

To obtain the maximal charge at fixed mass, we restore the original units. We need not invert the full mass envelope exactly. At fixed $M$, set $\eta=\ms M\to0$; Eq.~\eqref{eq:lower} and $Q\le2M$ give $Q/(2M)\le1-\eta/2+o(\eta)$ for charges near the supremum. Conversely, for any fixed $\zeta>0$ choose $Q=2M[1-(1/2+\zeta)\eta]$. The constructed small-area solution at this charge has mass $M[1-\zeta\eta+o(\eta)]<M$. At a fixed positive $H/Q<H_0$ the mass is larger than $M$ for sufficiently small $\eta$, since it is at least its GHS value by \eqref{eq:integrated}. The continuous area law \eqref{eq:area} supplies a regular solution with exactly the target mass. Sending $\zeta$ to zero establishes \eqref{eq:qbound}. The result describes the supremum of the charge at small scalar mass, not the charge of a regular degenerate horizon. We do not need to identify the exact mass minimizer at fixed nonzero $m_s$.

\section{Numerical checks and implications}
Table~\ref{tab:num} shows how the numerical mass approaches the predicted small-$\nu$ coefficient. The values come from the coupled radial equations, solved at $Q=1$ and $H=0.03,0.01,0.003,0.001,0.0003$ for each $\nu$. We solve by collocation in $\log(r/H)$ with a regular-horizon Taylor start; at $R=35/\nu$ we impose the leading forced magnetic scalar tail $\phi(R)=1/(k\nu^2R^4)$. The ADM estimate is the integral of the mass density with the outer correction $1/(4R)-1/(40\nu^2R^5)$. We denote by $M_{\rm extr}$ the mass extrapolated to zero area, obtained from a linear fit in $H^2$ using $H=0.0003,0.001$. In the underlying numerical study, repeating the extrapolation with $H=0.001,0.003$ and varying the wall, cutoff and tolerance give consistent results at the displayed precision. These are sensitivity tests, not certified interval bounds. The numerical test concerns the family we have constructed; the lower bound does not rely on it.
\begin{table}[!htbp]
 \centering
 \begin{tabular}{rrr}\toprule
 $\nu$ & $M_{\rm extr}/Q$ (extrapolated) & $(M_{\rm extr}/Q-1/2)/\nu$\\\midrule
 0.100 & 0.512069086 & 0.120691\\
 0.050 & 0.506135138 & 0.122703\\
 0.025 & 0.503095077 & 0.123803\\
 0.010 & 0.501245058 & 0.124506\\
 0.003 & 0.500374546 & 0.124849\\
 0.001 & 0.500124949 & 0.124949\\\bottomrule
 \end{tabular}
 \caption{Numerical approach to the coefficient $1/8=0.125$ in the quadratic potential. The extrapolated mass is an estimate of the selected branch endpoint, not an independent proof of the infimum.}\label{tab:num}
\end{table}

The large-mass correction and an estimate of the GHS-type extremal mass were given in Ref.~\cite{GH} (see Eq.~(4.15) for the former). The crossover and the small-area limit were studied in Refs.~\cite{HH,Tamaki}. The heavy-dilaton ADM correction was also obtained in Ref.~\cite{DRV}, where the light-dilaton expansion concerns the local geometry of a regular dyonic horizon rather than the ADM mass. Higher-derivative corrections include the local $O(m_s^{-2})$ operators induced by a heavy dilaton \cite[Sec.~4.2]{LNS} and deformations of the massless-dilaton theory \cite[Sec.~4.2]{AHLR}. By contrast, our light dilaton remains dynamical: infrared screening at $r\sim\ms^{-1}$ determines the initial departure from the massless bound in the interpolation of Ref.~\cite[Fig.~6]{WGC}, even for arbitrarily small horizon area.

These results have a bearing on the Weak Gravity Conjecture. Moduli stabilization separates the unstabilized and long-distance extremality bounds \cite[Sec.~III.F, Fig.~6]{WGC}. This mass-based comparison should be distinguished from criteria based on long-range repulsive forces \cite{HRR}. For $\ms>0$ the scalar-mediated force is screened at asymptotically large separations, but small black holes retain the dilatonic mass-to-charge relation. Let $M_p$ and $q_p$ be the geometric mass and RN-normalized charge of a particle of the same charge sign. If the total charge can be carried by a collection of identical particles separated at infinity, complete discharge of a black hole of mass $M$ and charge $q$ into those particles requires $M_p/|q_p|\le M/|q|$. In the limit of masses approaching the classical infimum, our result gives the kinematic benchmark
\[
 \frac{M_p}{|q_p|}\le\frac{M_{\min}(\sqrt2|q|,\ms)}{|q|}
 =\frac{1}{\sqrt2}+\frac{\ms|q|}{4}+o(\ms|q|).
\]
A particle satisfying the RN criterion $|q_p|/M_p>1$ need not be light enough for complete discharge of a small near-limiting dilatonic black hole. For a particle with $M_p/|q_p|=1/\sqrt2+\epsilon$, $0<\epsilon\ll1$, the leading energetic crossover occurs at $\ms|q|\simeq4\epsilon$, subject to charge quantization and within the regime $\ms|q|\ll1$. Thus the infrared correction progressively raises the limiting mass per unit charge on the dilatonic side. The argument is purely energetic. It does not prove the conjecture, nor does it show that the required particles or a discharge channel exist.

Let $Q_1,Q_2>0$ be the magnitudes of two charges of the same sign and comparable size, with fixed charge fractions in the small-mass limit. The energy difference between a single near-limiting black hole of total charge magnitude $Q_1+Q_2$ and two widely separated ones is
\begin{equation}
 M_{\min}(Q_1+Q_2,\ms)-M_{\min}(Q_1,\ms)-M_{\min}(Q_2,\ms)=\frac{\ms Q_1Q_2}{4}+o(\ms (Q_1+Q_2)^2).
\end{equation}
The tendency to fragment was already noted in Ref.~\cite{HH}; this equation gives the energy available for fragmentation, not a decay rate or a dynamical description of the process. In particular the small-area regime in a microscopic completion may be modified by higher-derivative and quantum effects. We make no claim about the full mass envelope at finite $\nu$, or about nonspherical solutions, dyons, or nonlinear stability.

\end{document}